\documentclass[aps,prb,twocolumn,10pt,superscriptaddress]{revtex4-2}
\usepackage[T1]{fontenc}
\usepackage{graphicx}
\usepackage{float}
\usepackage{placeins}
\usepackage{xcolor}
\usepackage{amsmath,amssymb}
\usepackage[hidelinks]{hyperref}
\newcommand{\hh}{\mathrm{hh}}
\newcommand{\lh}{\mathrm{lh}}
\newcommand{\dd}{\,\mathrm d}
\begin{document}
\title{Controlling Interband Magnetoabsorption in a Chain of Planar Quantum Rings}
\author{Maryam Mansouri}\email{maryammansouri@ysu.am}
\affiliation{Center for Modeling and Simulations of Nanostructures,
Department of Condensed Matter Physics, Yerevan State University, Yerevan, Armenia}
\author{Vram Mughnetsyan}\email{vram@ysu.am}\thanks{Corresponding author.}
\affiliation{Center for Modeling and Simulations of Nanostructures,
Department of Condensed Matter Physics, Yerevan State University, Yerevan, Armenia}
\author{Armen Harutyunyan}\email{armen.harutyunyan@ysu.am}
\affiliation{Center for Modeling and Simulations of Nanostructures,
Department of Condensed Matter Physics, Yerevan State University, Yerevan, Armenia}
\author{Albert Kirakosyan}\email{kirakosyan@ysu.am}
\affiliation{Center for Modeling and Simulations of Nanostructures,
Department of Condensed Matter Physics, Yerevan State University, Yerevan, Armenia}
\author{Vidar Gudmundsson}\email{vidar@hi.is}
\affiliation{Science Institute, University of Iceland, Dunhaga 3, IS-107 Reykjavik, Iceland}
\begin{abstract}
We investigate interband magnetoabsorption in a one-dimensional chain of planar InAs quantum rings under a transverse magnetic field. The electronic states are calculated using a Cartesian Fock-Darwin basis, which provides accurate results with relatively small basis function set, within a single-band effective-mass model for electrons and a projected Luttinger model incorporating heavy-hole–light-hole coupling. We analyze transition energies, oscillator strengths, and absorption spectra for transitions from the lowest valence miniband to the two lowest conduction minibands. We demonstrate that simultaneous flattening of the first conduction and valence minibands at specific magnetic fields concentrates the direct transition energies into a narrow spectral interval, producing pronounced absorption resonances. Away from these field values, miniband dispersion broadens the transition-energy distribution and reduces the peak absorption. The two optical channels exhibit markedly different behavior: the \(v_1\rightarrow c_1\) transition has substantial oscillator strength, whereas the \(v_1\rightarrow c_2\) transition is strongly suppressed by an approximate parity selection rule. These results establish magnetic-field-induced miniband-node formation as a mechanism for controlling the peak intensity and spectral width of interband absorption, with potential applications in tunable infrared absorbers and wavelength-selective photodetectors.
\end{abstract}\maketitle
\section{Introduction}
In semiconductor nanostructures quantum confinement is used to control the energies and optical transitions of electrons and holes. Quantum wells and wires retain extended motion in two and one dimensions, respectively, whereas quantum dots confine carriers in all three~\cite{YanVoonWillatzen2009}. A quantum ring (QR) also supports discrete levels, but its annular confinement allows a carrier to encircle a magnetic flux. In the ideal thin-ring limit, the Aharonov-Bohm phase produces an orbital spectrum that is periodic in the magnetic flux quantum, with successive changes in the angular momentum of the ground state~\cite{AharonovBohm1959, Thakur, Debbarma}. In a finite-width ring under a uniform perpendicular field, magnetic confinement also reshapes the carrier wave functions. Spectroscopy of self-assembled semiconductor rings has resolved a field-induced ground-state angular-momentum transition, and magnetotransport in $p$-type GaAs rings has demonstrated phase-coherent interference for holes~\cite{Lorke2000,Grbic2008}.
When neighboring rings are close enough for appreciable tunneling, their discrete levels broaden into minibands. A lateral chain combines closed paths within each ring with Bloch propagation along the chain. Both the flux through each ring and the field dependence of the coupling between rings  affects the miniband width and the location of its extrema. Epitaxial growth on quantum-dot superlattice templates has produced ordered chains, and laterally aligned two-dimensional ring arrays have been realized~\cite{WuChains2012,WuArrays2012,Wang2023,Chawner2019}. Calculations for square and rectangular ring superlattices showed that magnetic field, lattice symmetry, and light polarization control the absorption between conduction minibands~\cite{Aziz2020}.
In our earlier studies of one-dimensional planar ring chains, we found that conduction minibands can become nearly dispersionless at selected perpendicular magnetic fields, forming miniband nodes with signatures in magnetization and in absorption between conduction minibands~\cite{Mansoury2022}. A subsequent calculation including Hartree screening showed that electron-electron repulsion broadens the minibands and shifts the nodes to higher magnetic fields while preserving their optical signatures~\cite{Harutyunyan2025}. Our calculations for a concentric double QR showed that a perpendicular magnetic field can shift and weaken interband absorption involving heavy-hole states~\cite{Aziz2018}. These studies motivate examination of how the dispersions and wave functions of both carriers govern interband transitions in the chain of QRs. A narrow initial valence miniband can still contribute over a range of photon energies if the conduction miniband is dispersed. Conversely, near-parallel valence and conduction dispersions can concentrate transition energies into a narrow interval. On the other hand narrow and high peaks of the absorption spectrum may emerge if the valence and conduction
 miniband nodes appear for the same value of magnetic filed.
Near the zone center of a direct-gap III-V semiconductor, the lowest conduction states can be described with a single-band effective-mass model \cite{Yu2010, Kane1957}. The upper valence states require a multicomponent description of the heavy-hole (HH) and light-hole (LH) blocks. Strong vertical confinement separates their subband edges, while the in-plane momentum terms of the Luttinger Hamiltonian can still couple their envelopes. A perpendicular magnetic field enters those terms through the kinetic momenta, so changing the field strength can alter the valence-state composition as well as the miniband energies~\cite{LuttingerKohn1955,Luttinger1956,PedersenChang1997,MiserevSushkov2017,Tito2023,Willmering2018,Kotova2018,Pico2026}. The HH and LH components contribute different Bloch dipole amplitudes. Their coherent sum, weighted by the respective electron-hole envelope overlaps, determines the strength of a transition for a given polarization~\cite{HaugKoch2004}.
In the long-wavelength limit, interband absorption couples states at the same miniband-associated Bloch wave vector along the chain. The spectrum therefore samples the distribution of direct transition energies across the one-dimensional  first Brillouin zone (FBZ), weighted by the corresponding oscillator strengths. A field-induced shift in the absorption energy and a redistribution of optical weight occur independently, and linewidth broadening merges features from distinct regions of the zone~\cite{HaugKoch2004}. Electron-hole attraction further modifies the near-edge spectrum~\cite{HaugKoch2004,AltarelliLipari1974}. In individual rings, theory predicts that magnetic flux can change the optical activity of a polarized exciton~\cite{Govorov2002}. The independent-particle response provides a baseline for identifying spectral changes due to the orbital motion and valence-band mixing.
Here we calculate the $v_1\to c_1$ and $v_1\to c_2$ magnetoabsorption spectra of a planar QR chain using a single-band electron Hamiltonian and a projected Luttinger Hamiltonian that couples heavy and light holes. At miniband-node fields, weak dispersion of the direct interband transition energies concentrates optical weight into sharp absorption peaks. Away from the nodes, a wider distribution of transition energies produces broader spectra with lower peak absorption coefficients. The sensitivity of the peak height and spectral width to magnetic field suggests a route to wavelength-selective infrared absorption and detection.
\section{Theoretical model}
We consider a QR chain with period $a$ along $x$, lateral confinement along $y$, and strong size quantization along $z$. A perpendicular magnetic field $\mathbf B=B\hat{\mathbf z}$ modifies the orbital motion and the coupling between heavy-hole (HH) and light-hole (LH) envelopes. We retain the lowest miniband for transverse motion, neglecting Zeeman splitting and electron-hole Coulomb interactions, because they will lead only to quantitive corrections in the results \cite{Harutyunyan2025}.
 The lateral potential is
\begin{equation}
\begin{split}
 V_s(x,y)=V_{0s}\bigl[&-v_1e^{-t_1(gy)^2}\cos^2(g x/2)\\
 &+v_2e^{-t_2(gy)^2}\cos^4(g x/2)+v_3 (gy)^2\bigr].
\end{split}
\label{eq:potential}
\end{equation}
Here $V_{0s}$ sets the confinement energy ($V_{0e}$ for electrons and $V_{0h}$ for holes), $v_i,t_i$ are parameters governing the band edge modulation and $g=2\pi/a$ is the reciprocal lattice constant. We use Landau gauge for the magnetic vector potential, so that in the Gaussian cgs units the canonical momentum components are $\Pi_x=p_x-eBy/c$ and $\Pi_y=p_y$, respectively with $e$ being the elementary charge.
Electron minibands follow from the effective-mass Hamiltonian and its matrix in the Fock-Darwin basis $\lvert n, k, G \rangle _{e}$ with $k\in[-\pi / a, \pi / a)$, and $G=gn_x$, with integer $n_x$ and $k_G = k + G$ \cite{Mansoury2022, Harutyunyan2025, Harutyunyan2026}:
\begin{equation}\label{eq:electron-hamiltonian}
H_e=\frac{\Pi_x^2+p_y^2}{2m_e}+V_e(x,y),
\end{equation}
\begin{equation}\label{eq:electron-matrix}
(H_e)_{nG,mG'}=\delta_{nm}\delta_{GG'}\varepsilon_{s;n}(k_G)+\langle nG\rvert V_e\lvert mG'\rangle.
\end{equation}

Due to a strong confinement in $z$ direction one can use a wave function for an infinite well of width $d$, $\chi(z)=\sqrt{2/d}\sin(\pi z/d)$ which leads to $\langle k_z\rangle=0$ and $\langle k_z^2\rangle=(\pi/d)^2$. 
Turning to the hole states, we measure energies relative to the heavy-hole (HH) ground-state energy for motion along $z$. The light-hole (LH) ground-state energy is higher by $\Delta_z$. The four-component Luttinger matrix in the basis $|3/2,3/2\rangle$, $|3/2,1/2\rangle$, $|3/2,-1/2\rangle$, $|3/2,-3/2\rangle$ takes the form \cite{LuttingerKohn1955,Luttinger1956,Winkler}
\begin{equation}
\mathcal H_{4}=\begin{pmatrix}
H_{hh}&-S&-C_{\rm sym}&0\\
-S^{\dagger}&H_{lh}+\Delta_z&0&-C_{\rm sym}\\
-C_{\rm sym}^{\dagger}&0&H_{lh}+\Delta_z&S\\
0&-C_{\rm sym}^{\dagger}&S^{\dagger}&H_{hh}
\end{pmatrix},
\label{eq:H4}
\end{equation}
where $H_{hh}$ and $H_{lh}$ are the diagonal HH and LH orbital operators, $C_{\rm sym}$ is the in-plane HH-LH coupling defined below, and $S$ collects terms proportional to $k_z$ and an in-plane momentum. In the quasi-2D limit, the motion along $z$ is frozen into the even parity lowest subband $\chi(z)$, for which $\langle k_z\rangle=0$. Consequently the matrix elements of $S$ vanish, and the four-component matrix separates into two independent HH-LH blocks. We retain the first block with $2\times2$ Hamiltonian (neglecting the Zeeman splitting):
\begin{equation}
 \mathcal H_h=\begin{pmatrix}H_{hh}&-C_{\rm sym}\\-C_{\rm sym}^{\dagger}&H_{lh}+\Delta_z\end{pmatrix},
 \quad H_s=\frac{\Pi_x^2+p_y^2}{2m_s}+V_s,
\label{eq:H}
\end{equation}
whith $\Delta_z=2\gamma_2\hbar^2(\pi/d)^2/m_0$. 
We adopt the diagonal-model masses $m_\hh=m_0/(\gamma_1-\gamma_2)$ and $m_\lh=m_0/(\gamma_1+\gamma_2)$. The symmetrized mixing operator is
\begin{equation}
 C_{\rm sym}=\frac{\sqrt3\hbar^2}{2m_0}
 \left[\gamma_2(k_x^2-k_y^2)
 -i\gamma_3\ (k_xk_y+k_yk_x)\right],
\label{eq:C}
\end{equation}
where $k_x=\Pi_x/\hbar$, $k_y=p_y/\hbar$, and $\gamma_i$ are the Luttinger parameters.
Including the parabolic term of Eq.~\eqref{eq:potential} in the unperturbed Hamiltonian leads to shifted Cartesian  Fock-Darwin oscillators with
\begin{equation}\label{eq:fd-oscillator-parameters}
\begin{gathered}
\Omega_s=\sqrt{\omega_{0s}^2+\omega_{cs}^2},\quad
 \omega_{0s}^2=\frac{8\pi^2V_{0s}v_3}{m_sa^2},\quad
 \omega_{cs}=\frac{eB}{m_sc}.
\end{gathered}
\end{equation}
The transverse functions are expressed by means of Hermit polynomials $H_{n}(\xi_{s,G})$: $\varphi_{s;nG}(y)=H_n(\xi_{s;G})e^{-(\xi_{s;G})^2/2}/[\pi^{1/4}\sqrt{2^nn!l_s}]$, with $\xi_{s;G}=(y-y_{s;G})/l_s$, where $l_s=\sqrt{\hbar/m_s\Omega_s}$, $y_{sG}=l_s^2 k_G \omega_{cs}/ \Omega_s$. Thus $\langle x,y|n, k, G\rangle_{s}=a^{-1/2}e^{ik_G x}\varphi_{s; nG}(y)$ is the normalized over the period of the QR chain basis function for HH (s $\rightarrow$ hh) or LH (s $\rightarrow$ lh). Its eigenvalues are
\begin{equation}
 \label{eq:oscillator-energy}
 \varepsilon_{s;n}(k_G)=\hbar\Omega_s(n+\tfrac12)
 +\frac{\hbar^2 k_G^2}{2m_s}\frac{\omega_{0s}^2}{\Omega_s^2}.
\end{equation}
The residual periodic potential has the following matrix elements:
\begin{equation}
 \label{eq:potential-matrix-elements}
 V_{s; nG} ^{mG'}=V_{0s}[-v_1c_1(j)J_{s; nG} ^{mG'}(t_1)+v_2c_2(j)J_{s; nG} ^{mG'}(t_2)],
\end{equation}
where $j=G-G'$, and the overlap integral is
\begin{equation}\label{eq:J-overlap}
J_{s;nG}^{mG'}(t)=\int_{-\infty}^{\infty}\varphi_{s;nG}(y)\varphi_{s;mG'}(y)e^{-t(gy)^2}\,\mathrm{d}y.
\end{equation}
The Fourier coefficients are
\begin{equation}
\begin{aligned}
 c_1(j)&=\tfrac12\delta_{j0}+\tfrac14(\delta_{j1}+\delta_{j,-1}),\\
 c_2(j)&=\tfrac38\delta_{j0}+\tfrac14(\delta_{j1}+\delta_{j,-1})
 +\tfrac1{16}(\delta_{j2}+\delta_{j,-2}).
\end{aligned}
\end{equation}
The potential therefore couples reciprocal indices differing by at most two.
For fixed $G$, we define $q_G=ak_G-\beta y/a$, $\beta=eBa^2/\hbar c$ and Eq.~\eqref{eq:C} becomes
\begin{equation}
 C_{\rm sym}=\frac{\sqrt3\hbar^2}{2m_0}
 [
 \gamma_2((q_G/a)^2+\partial_y^2)-\gamma_3((2q_G/a)\partial_y-\beta/a^2)].
\end{equation}
The mixing operator has no explicit $x$ dependence. Integration over one period in $x$ therefore gives $\delta_{GG'}$, so the HH-LH mixing connects oscillator levels with the same reciprocal-lattice vector. The upper-right block has matrix elements
\begin{equation}
 \label{eq:mixing-matrix-elements}
 M_{nG}^{mG'}=-\delta_{GG'}\int_{-\infty}^{\infty}
 \varphi_{hh;nG}(y)\,C_{\rm sym}\varphi_{lh;mG}(y)\dd y,
\end{equation}
where the differential operator acts on the LH function to its right. We evaluate these derivatives using the Hermite relation $H_m'(\xi)=2mH_{m-1}(\xi)$ for $m\geq1$ and differentiating the Gaussian factor. The lower-left block is the Hermitian adjoint of $M$.
The diagonal HH and LH blocks contain the oscillator energies and periodic-potential matrix elements. The LH block also carries the offset $\Delta_z$. At each $(k,B)$, diagonalizing Hamiltonian~\eqref{eq:H} yields the hole energies $E_{h,\nu}(k,B)$ and the expansion coefficients of the HH and LH envelopes. The electron energies $E_{e,\mu}(k,B)$ follow from the separate single-band calculation. Convergence should be checked by increasing both the basis truncation and by refining the Bloch grid.

Now consider interband transitions and light absorption in QR chain. We factor the interband dipole matrix element $D_{\mu \nu}$ into a cell-periodic Bloch contribution and an envelope contribution \cite{Bastard, Vascko}, $D_{\mu\nu}=d_{cv}S_{\mu\nu}$, where $S_{\mu\nu}$ is the dimensionless electron-hole envelope overlap for the valence miniband $\mu$ and the conduction miniband $\nu$ at the same $k$ and $B$. The bulk dipole obeys $d_{cv}\simeq\hbar p_{cv}/(m_0E_g)$, with the band gap $E_{g}$ and $|p_{cv}|^2=m_0E_P/4$ in the Kane convention used here~\cite{Vascko}. For a mixed hole, HH and LH contributions add coherently with their respective Bloch dipoles, so their relative phases affect the amplitude before it is squared. 
The oscillator strength and its zone average are, respectively,
\begin{equation}
\begin{gathered}
 f_{\mu\nu}=\frac{2m_0\Delta E_{\mu\nu}(k)}{\hbar^2}|D_{\mu\nu}(k)|^2
\simeq\frac{E_P\Delta E_{\mu\nu}(k)}{2E_g^2}|S_{\mu\nu}|^2,\\
 \langle f_{\mu\nu} (k,B) \rangle_{k} =\frac{a}{2\pi}\int_{-\pi/a}^{\pi/a}f_{\mu\nu}(k,B)\dd k.
\end{gathered}
\end{equation}
For each occupied-to-empty transition at wave vector $k$, the absorption contribution is centered at the transition energy $\Delta E_{\mu\nu}(k)$. We represent its finite linewidth by a normalized Lorentzian with energy half-width at half-maximum $\eta$ and sum the broadened contributions over the sampled zone:
\begin{equation}\label{eq:absorption-spectrum}
\begin{aligned}
\alpha(\omega,B)=&\frac{\alpha_0}{N_k \hbar \omega}
\sum_k\frac{\Delta E_{\mu\nu }(k)}2 f_{\mu\nu}(k,B)\\
&\times\frac{\eta/\pi}
{(\Delta E_{\mu\nu}(k)- \hbar \omega)^2+\eta^2},
\end{aligned}
\end{equation}
where $\hbar\omega$ is the incident photon energy, $\alpha_0=4\pi^2e^2\hbar/n_rcm_0\Omega_0$, $N_{k}$ is the number of $k$-states considered in each miniband, $\eta$ is the broadening parameter, $n_r$ is the refractive index, and $\Omega_0$ is the unit cell volume.
The parameter values  used in numerical calculations are $a=30$ nm, $d=2$ nm, $(v_1,v_2,v_3)=(1,4.5,0.05)$, $(t_1,t_2)=(0.15,0.45)$, $V_{0h}=30$ meV, and $V_{0e}=45$ meV. The electron effective mass $m_{e}=0.023m_{0}$ and the values of the Luttinger parameters $\gamma_1=20.4, \gamma_2 =8.3$ correspond to InAs material. The reported cutoffs are $0\le n\le5$, $|n_{x}|\le5$. Further we will consider transitions from the first valence miniband to the first ($v_1\to c_1$) and to the second ($v_1\to c_2$) minibands of the conduction band.
Numerical convergence was verified by increasing the basis 
cutoffs $n_l^{\max}$ and $n_x^{\max}$ from 5 to 6 independently. 
The resulting energy variations remained below $0.26\%$ 
for electrons and $0.08\%$ for holes, indicating satisfactory 
convergence of the lowest miniband energies at the tested 
parameters.
\begin{figure}
    \centering
    \includegraphics[width=1
    \linewidth]{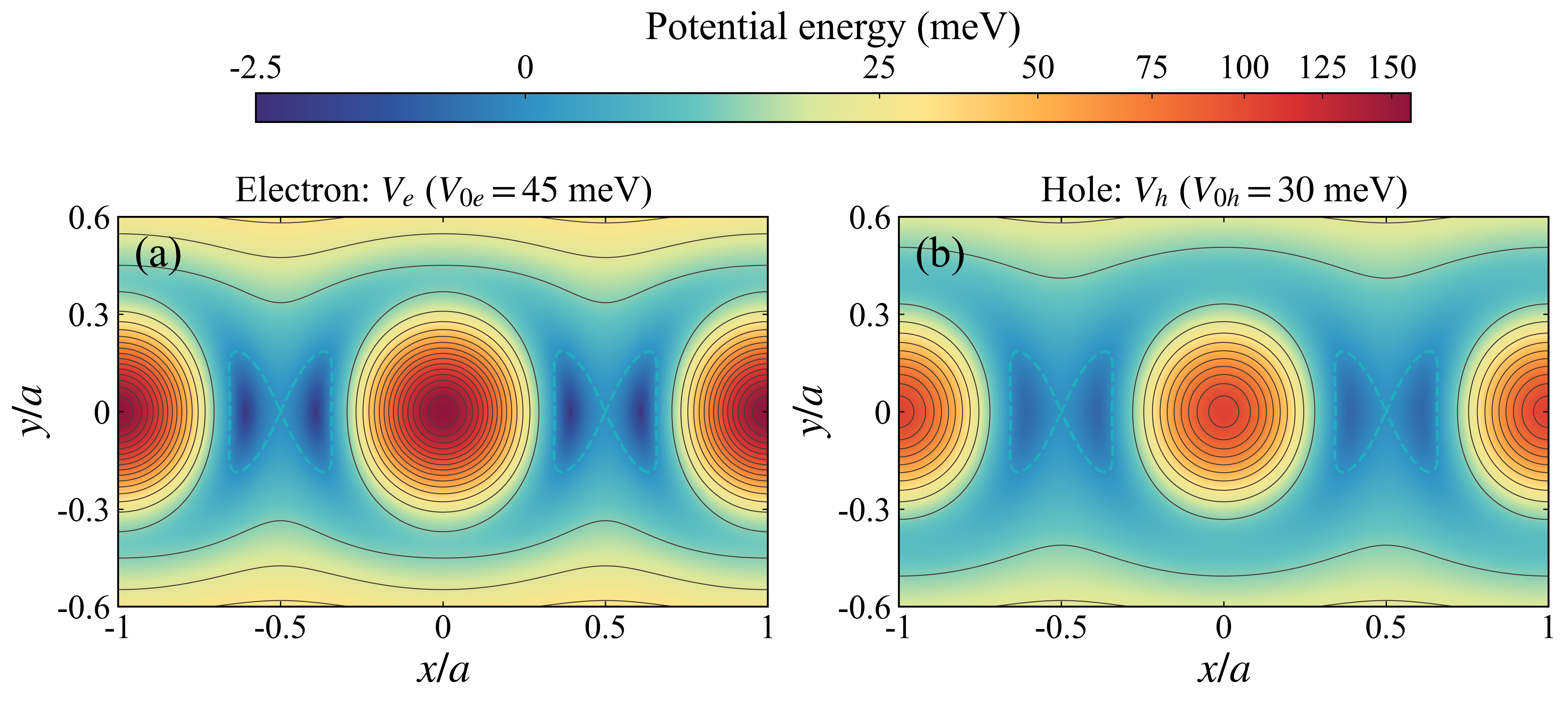}
    \caption{Two-dimensional electron and hole confinement
    potentials from Eq.~\eqref{eq:potential}, plotted over
    two lattice periods in $x$ and the transverse interval
    $-a/2\le y\le a/2$. The color scale gives the potential
    energy in meV.}
    \label{fig:potential}
\end{figure}
\begin{figure}
    \centering
    \includegraphics[width=0.97\linewidth]{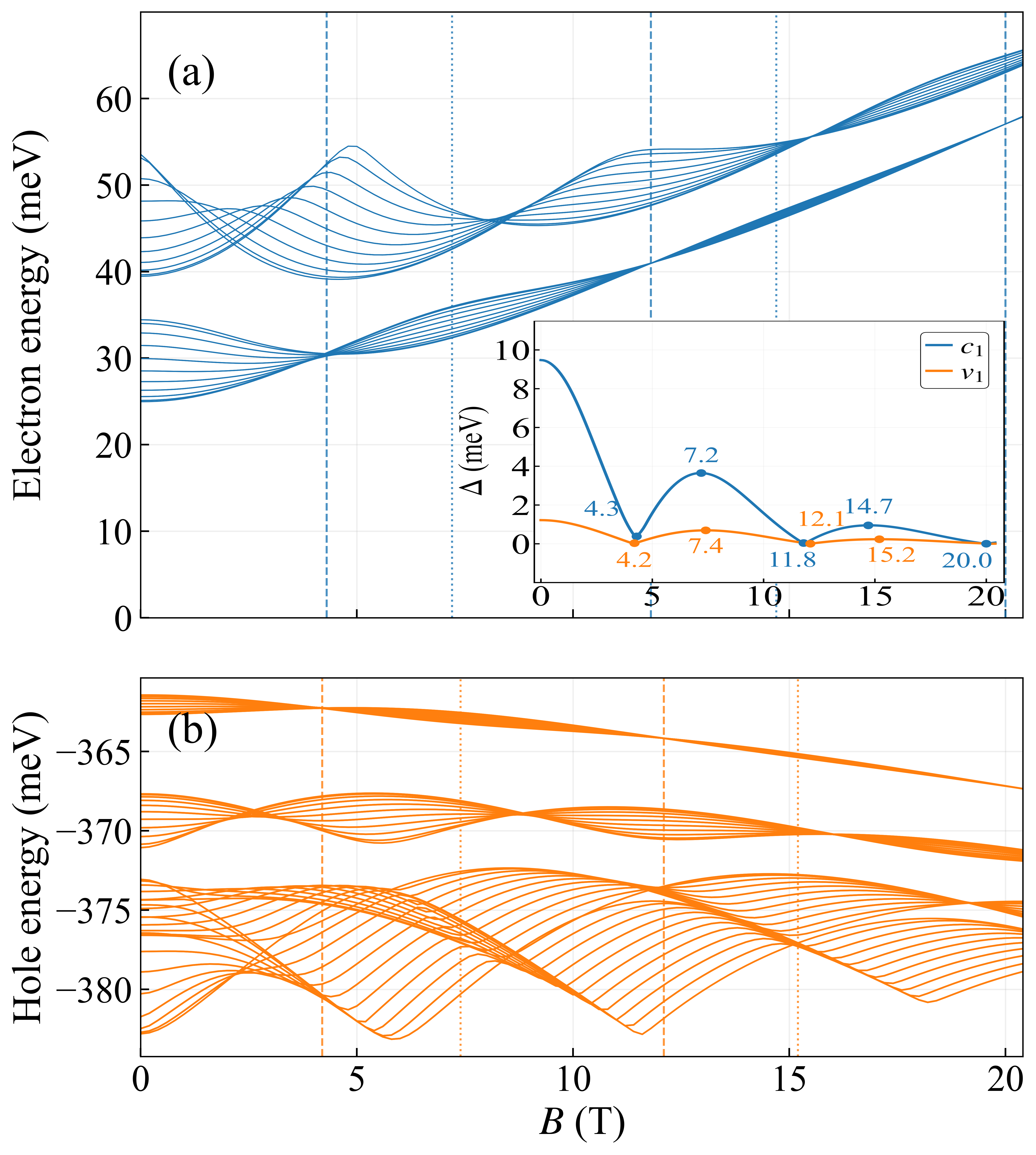}
    \caption{Conduction and valence miniband spectra for the QR chain as functions of the perpendicular magnetic field $B$.
    The inset shows the widths ($\Delta$) for the first conduction and
    valence minibands, with the magnetic field values (in T) of their local minima and maxima
    marked.}
    \label{fig:bands_with_nodes_inset}
\end{figure}
\begin{figure}[htbp]
    \centering

    \includegraphics[width=0.45\textwidth]
    {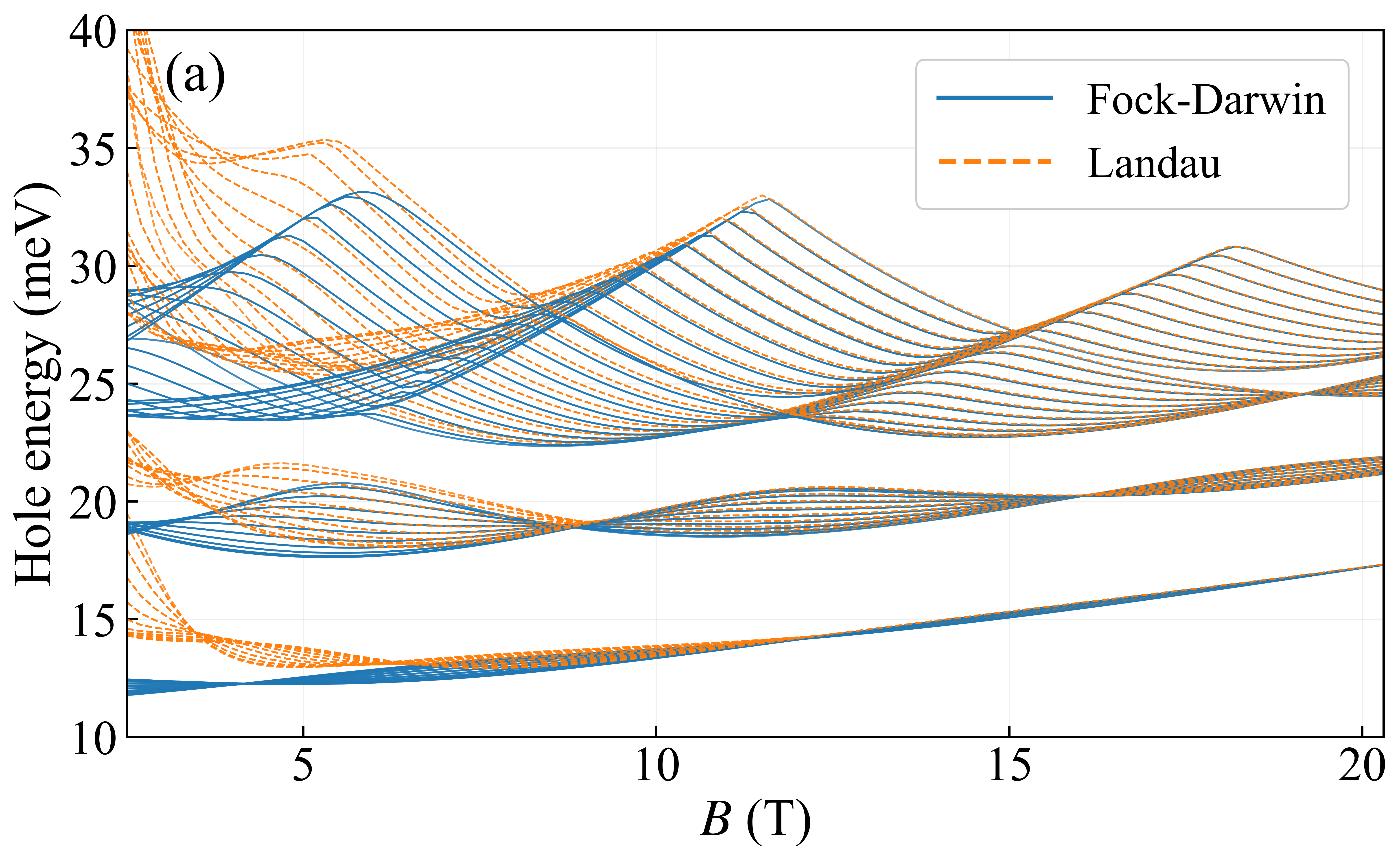}


    \includegraphics[width=0.97\linewidth]
    {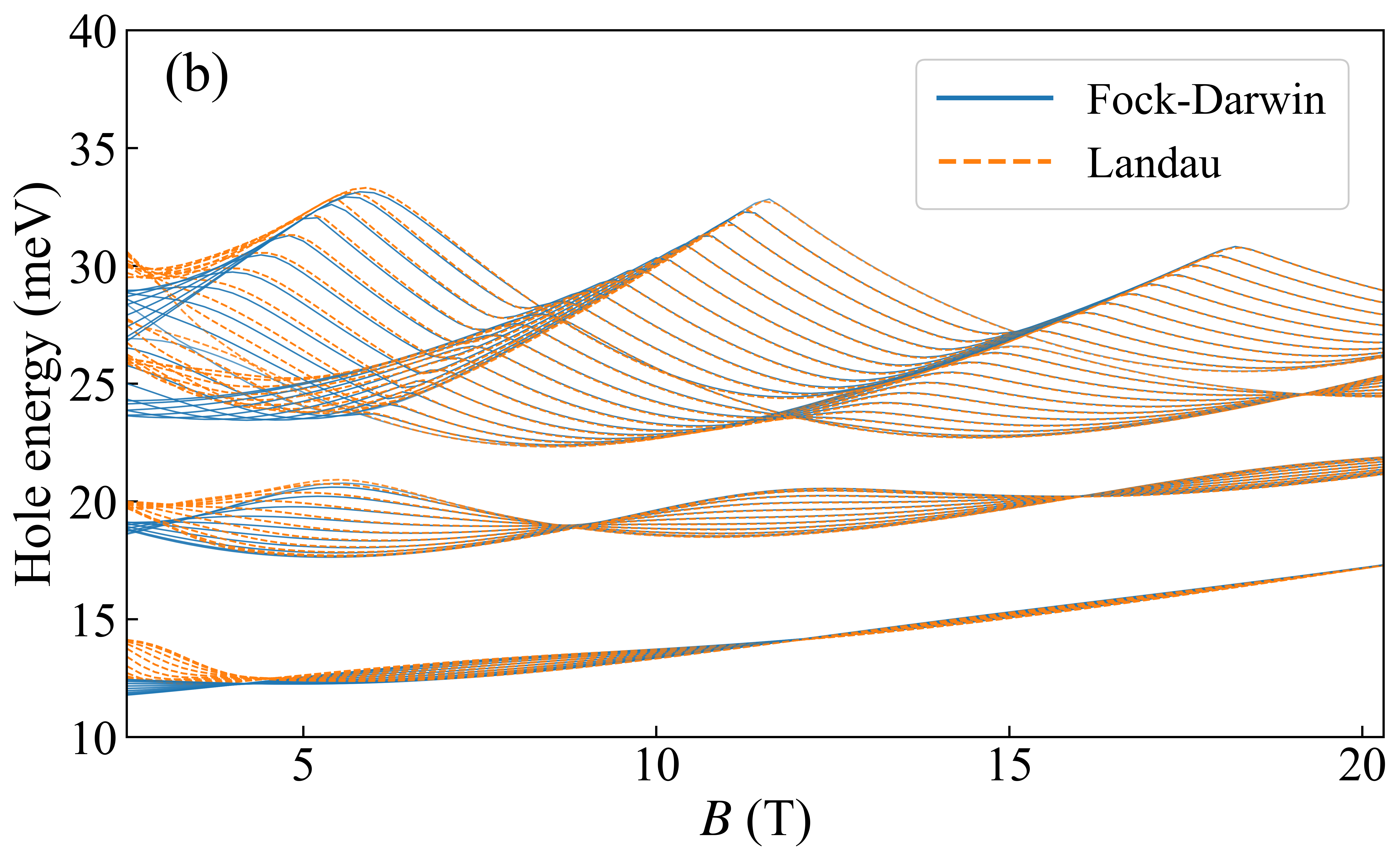}

    \caption{Comparison of the hole miniband energy spectra
    calculated using the Fock-Darwin and Landau bases.
    The Fock-Darwin basis cutoffs are fixed at
    $n_l^{\max}=n_x^{\max}=5$ in both panels, while the
    Landau basis cutoff is set to (a) $n_l^{\max}=5$
    and (b) $n_l^{\max}=10$, with $n_x^{\max}=5$
    in both cases.}

    \label{fig:basis_convergence}
\end{figure}
\section*{Discussion}
Fig.\ \ref{fig:potential} maps the electron and hole potentials defined by Eq.~\eqref{eq:potential} over two lattice periods. Both profiles are periodic along $x$ and confined along $y$; their different energy scales follow from $V_{0e}$ and $V_{0h}$. The parameter values used in the potential profile calculation are chosen to provide large enough values for maximum miniband widths and the first nodes occurring for comparatively small values of magnetic field induction. These potentials form the confinement and modulation terms used to calculate the minibands in Fig.~\ref{fig:bands_with_nodes_inset}.
Fig.~\ref{fig:bands_with_nodes_inset} shows the calculated InAs conduction [Fig.~\ref{fig:bands_with_nodes_inset}(a)] and valence [Fig.~\ref{fig:bands_with_nodes_inset}(b)] minibands near the corresponding band edge as the perpendicular magnetic field increases. Both for conduction and valence electrons the first two minibands are well separated and reveal band-to-node transformations with the change of magnetic field which is in accordance with our previous results for electronic minibands \cite{Mansoury2022, Harutyunyan2025, Harutyunyan2026}. However, in contrast to our previous works, parameter values considered here lead to some deformation of the cylindrical symmetry of QRs, due to which the nodes in the second and higher minibands for smaller values of $B$ are distorted. In the conduction (valence) band, the minibands move to higher (lower) energy and tend to Landau states for strong enough magtnetic fields. The miniband widths in the valence band are smaller due to larger effective masses for HH and LH comparing with one for electron. However we should keep in mind, that there are finite contributions from both the HH and LH states in each miniband of the valence band. In the inset of Fig.~\ref{fig:bands_with_nodes_inset} the dependencies of the minibands' width on $B$ are illustrated for the first conduction (blue line) and valence (red line) minibands with the notations of the magnetic field values corresponding to miniband width minima (indicated by perpendicular dashed lines in the figure) and maxima (indicated by perpendicular dotted lines in the figure). The energy reference for both panels of Fig.~\ref{fig:bands_with_nodes_inset} is the conduction band edge which corresponds to the minimum potential energy of the harmonic oscillator in $y$ direction considered for basis states. A large difference between the widths of the first minibands in the conduction and valence bands is obvious, while the minima are very close to zero and happen at approximately same values of magnetic field. The magnetic-field-induced changes in the band structure have a strong effect on the interband transitions and absorption spectra. In particular, shifts of the band edges and changes in miniband dispersion alter the transition energies and the distribution of optical strength across the spectra.
\begin{figure}
    \centering
    \includegraphics[width=0.97\linewidth]{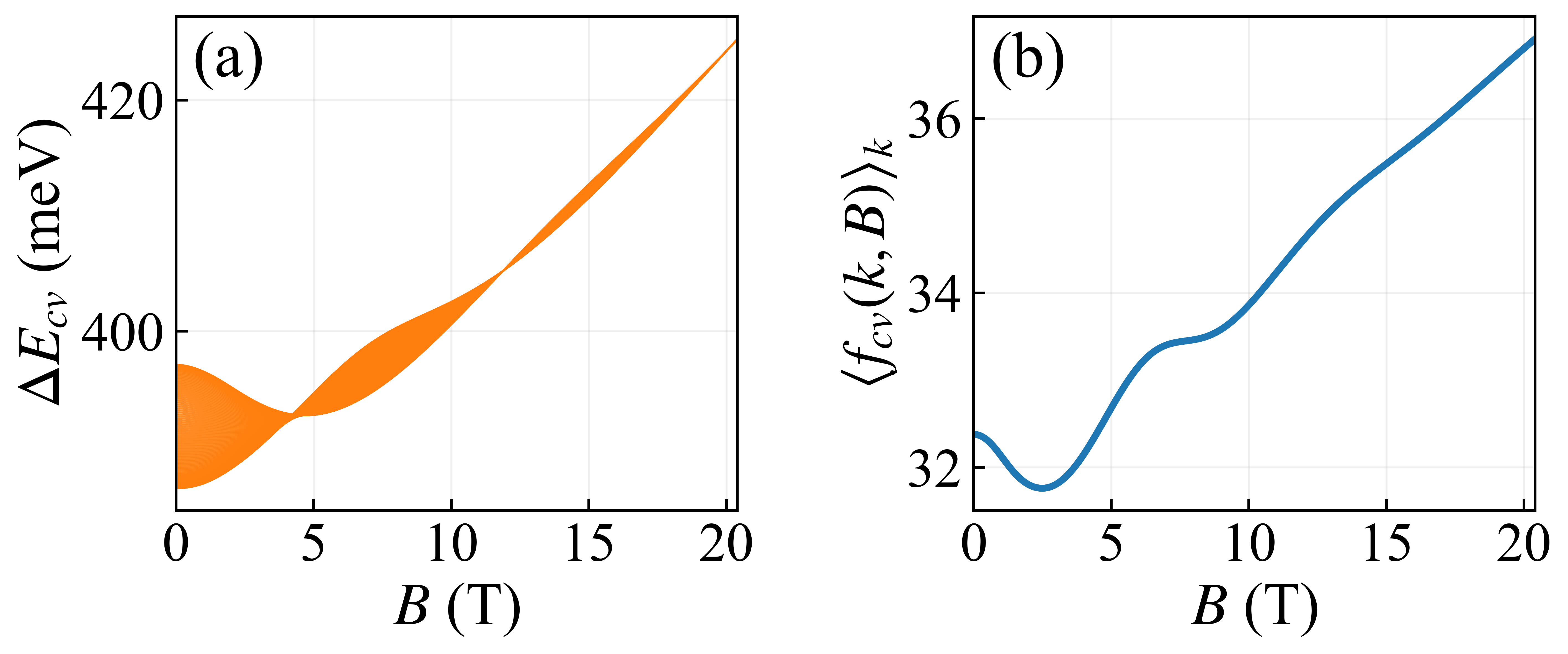}
    \includegraphics[width=0.99\linewidth]{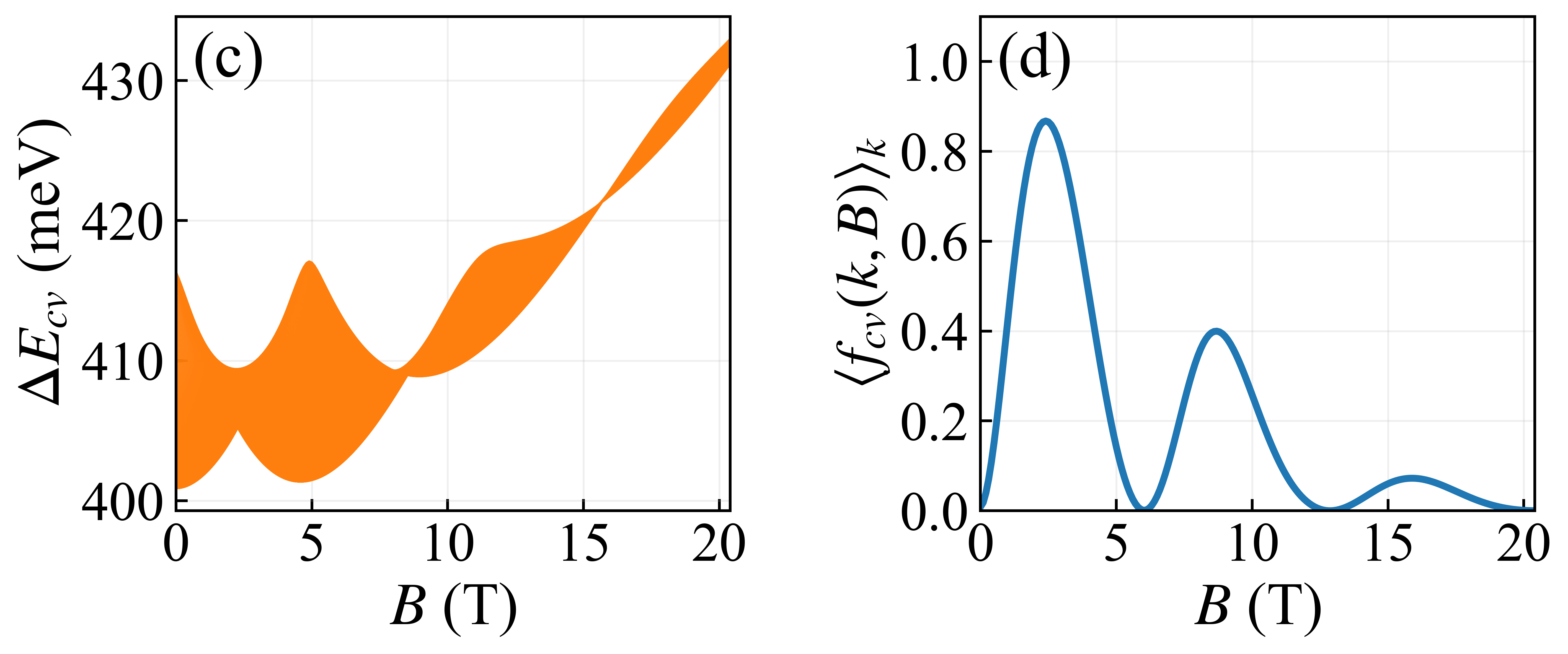}
    \caption{Interband transition energies and oscillator strengths
    as functions of the perpendicular magnetic field $B$.
    The upper and lower rows correspond to the
    $v_1 \rightarrow c_1$ and $v_1 \rightarrow c_2$
    transitions, respectively.}
    \label{fig:interband_transitions}
\end{figure}

Fig.~\ref{fig:basis_convergence} presents a comparison of the hole miniband spectra calculated using the Cartesian Fock-Darwin and Landau bases. These two basis representations are closely related: the Landau basis can be regarded as the limiting case of the Fock-Darwin basis when the parabolic confinement frequency ($\omega_{0s}$) tends to zero and the effective oscillator frequency ($\Omega_s=\sqrt{\omega_{0s}^{2}+\omega_{cs}^{2}}$) approaches the cyclotron frequency.
In Fig.~\ref{fig:basis_convergence}(a), where the cutoffs for both bases are fixed at $n_l^{\max}=n_x^{\max}=5$ both approaches reproduce the overall magnetic-field evolution and characteristic structure of the hole minibands. Nevertheless, significant deviations between corresponding minibands are visible for smaller values of magnetic field, particularly near the extrema of the minibands. These differences are substantially reduced by increasing the Landau-basis cutoff to $n_l^{\max}=10$, as demonstrated in Fig.~\ref{fig:basis_convergence}(b), while keeping $n_x^{\max}=5$ (Note that the change in $n_x^{max}$ from $5$ to higher values leads to no change in the results with extremely high accuracy).
The resulting spectra exhibit a very close correspondence over the entire magnetic-field interval, indicating that the Landau-basis expansion approaches the Fock-Darwin results as more oscillator states are included. This behavior is consistent with the limiting relationship between the two bases and demonstrates the importance of an adequate basis size for accurately describing the magnetic-field-dependent hole states. The excellent agreement obtained for stronger magnetic fields and at the larger cutoff confirms the numerical reliability of the Fock–Darwin representation and supports its use in the subsequent calculations of interband optical transitions. This also means that the use of Fock-Darwin basis can play a crucial role for optimizing the computational time when considering more complex systems with interparticle interactions included.

Figures~\ref{fig:interband_transitions}(a) and (c) present the magnetic-field dependence of the interband transition energies calculated for 601 equidistant $k$-points in the FBZ, whereas Figs.~\ref{fig:interband_transitions}(b) and (d) show the corresponding Brillouin-zone-averaged oscillator strengths for the $v_1\to c_1$ ((a) and (b)) and $v_1\to c_2$ ((c) and (d)) transitions, respectively. As can be seen from the figure, the $v_1\to c_2$ transitions exhibit a broader distribution of transition energies over the quasi-momentum values than the $v_1\to c_1$ transitions. This broader energy distribution results not only from the larger width of the second conduction miniband, but also from the opposite ordering of its energy levels with respect to quasimomentum compared with the first miniband. Combined with the selection rule requiring optical transitions to occur between states with the same quasimomentum, this leads to a larger spread of transition energies for the $v_1\to c_2$ transitions. At certain values of the magnetic-field induction, the $v_1\to c_1$ transition energy is identical throughout the entire FBZ because the nodes of the first conduction and valence minibands occur at the same magnetic-field values.

\begin{figure}
    \centering
    \includegraphics[
        width=0.97\linewidth,
        keepaspectratio
    ]{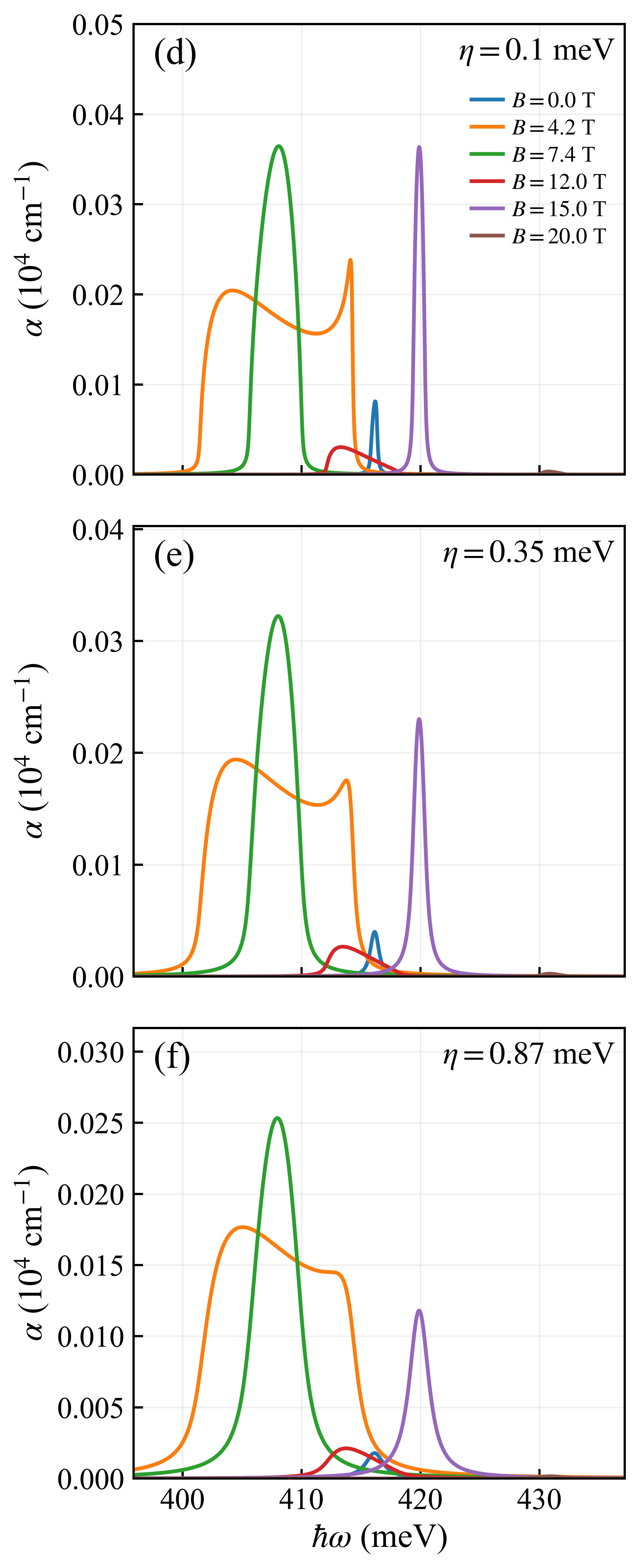}
    \caption{Magnetoabsorption spectra for the $v_1\to c_2$
    interband transition at different perpendicular magnetic
    fields for three broadening energies:
    (d) $\eta=0.1$ meV,
    (e) $\eta=0.35$ meV, and
    (f) $\eta=0.87$ meV.}
    \label{fig:magnetoabsorption_v1_c2}
\end{figure}

It is evident that the Brillouin-zone-averaged oscillator strength for the $v_1\to c_1$ transitions is considerably larger than that for the $v_1\to c_2$ transitions. For both types of transitions, the oscillator strengths exhibit nonmonotonic behavior (Figs.~\ref{fig:interband_transitions}(b) and ~\ref{fig:interband_transitions}(d)), characterized by oscillations whose amplitudes gradually decrease with increasing magnetic field. Interestingly, the local minima of the oscillator strength for the $v_1\to c_1$ transitions coincide with the local maxima for the $v_1\to c_2$ transitions. These extrema occur at magnetic-field values that do not correspond to the miniband nodes; nevertheless, the oscillatory behavior is directly related to the band-to-node periodic transformations in the energy spectrum. At sufficiently high magnetic fields, the oscillator strength for the $v_1\to c_1$ transitions increases almost linearly, as the initial and final states progressively approach Landau states with increasing localization and envelope overlap. In contrast, the oscillator strength for the $v_1\to c_2$ transitions tends to zero, exhibiting damped oscillations along the way. This behavior originates from the opposite parity of the ground and first excited Landau states to which the electron and hole states converge in the high-field limit. The small but nonzero values of the $v_1\to c_2$ oscillator strength at intermediate magnetic fields arise from the broken parity of the states at intermediate points of the FBZ. However, this oscillator strength becomes almost zero at magnetic-field values corresponding to the miniband nodes.
\begin{figure}
    \centering
    \includegraphics[
        width=0.97\linewidth,
        keepaspectratio
    ]{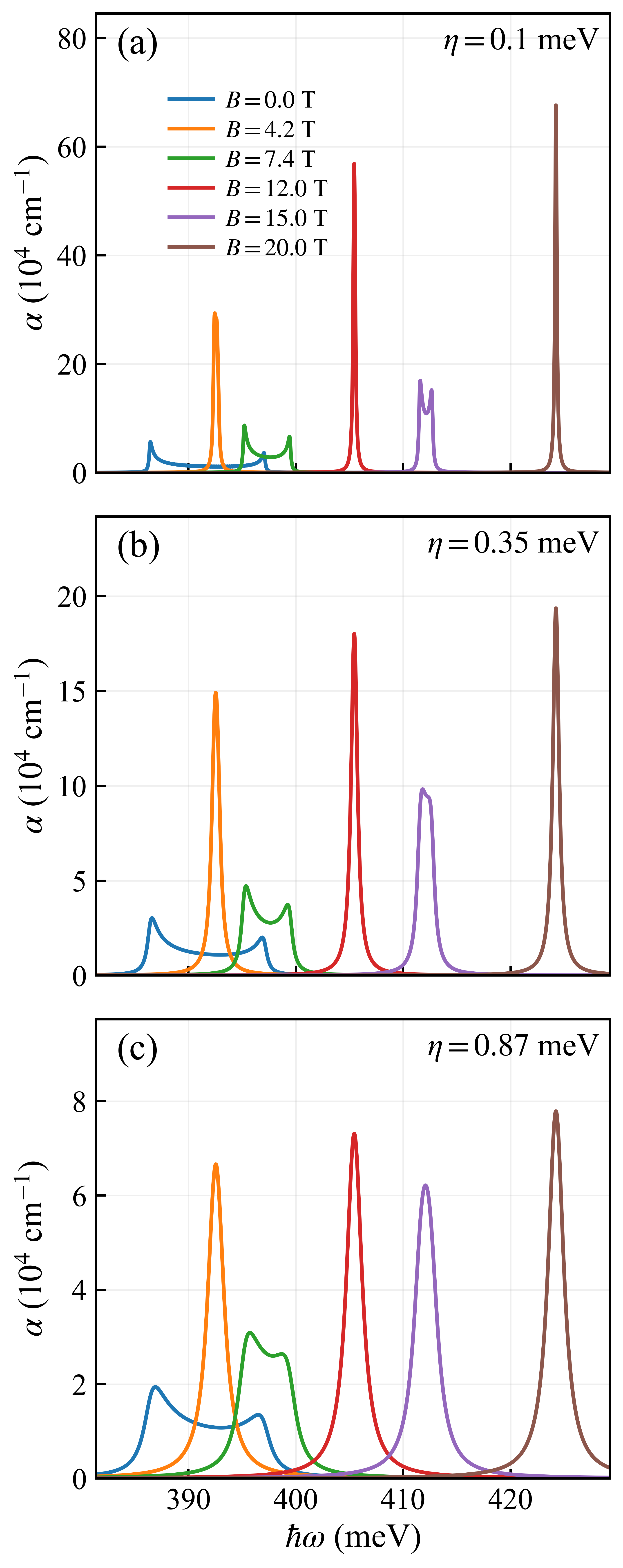}
    \caption{Magnetoabsorption spectra for the $v_1\to c_1$
    interband transition at different perpendicular magnetic
    fields for three broadening energies:
    (a) $\eta=0.1$ meV,
    (b) $\eta=0.35$ meV, and
    (c) $\eta=0.87$ meV.}
    \label{fig:magnetoabsorption_v1_c1}
\end{figure}
Figs.~\ref{fig:magnetoabsorption_v1_c1} and \ref{fig:magnetoabsorption_v1_c2} show the magnetoabsorption spectra for the $v_1\to c_1$ and $v_1\to c_2$ transitions, respectively at three different values of the Lorentzian half-width. 

First of all one can distinguish two different types of absorption spectrum in Fig.~\ref{fig:magnetoabsorption_v1_c1}.

\begin{figure}[!t]
    \centering
    \includegraphics[
        width=0.97\linewidth,
        keepaspectratio
    ]{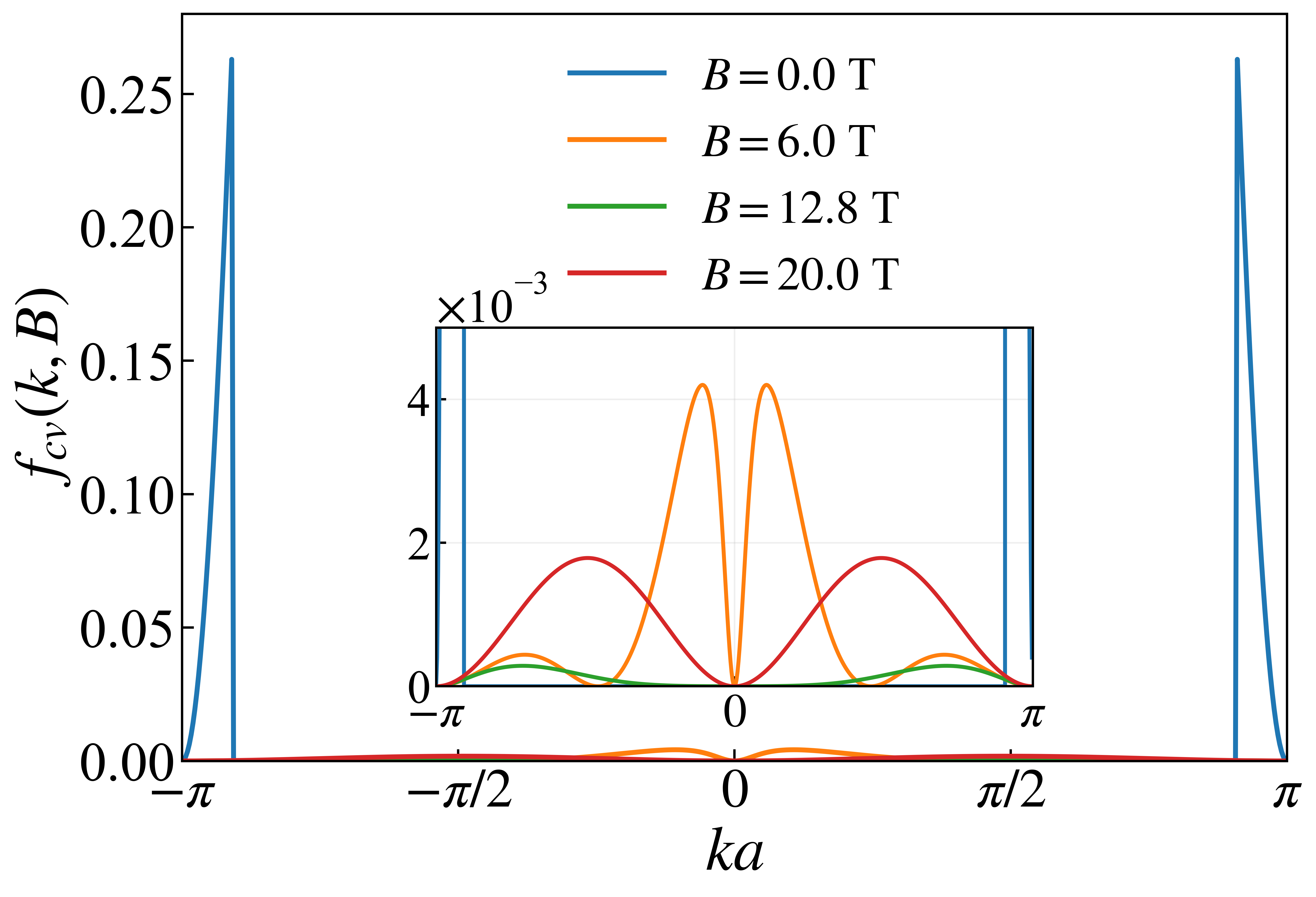}
    \caption{Oscillator strength for the $v_1\rightarrow c_2$ transitions as a function
    of the dimensionless Bloch wave number $ka$ at selected values of the
    magnetic field induction $B=0$, $6$T, $12.8$T, and $20$T.
    The inset shows a magnified view of the low-oscillator-strength
    region, highlighting the $k$ dependence at finite magnetic fields.}
    \label{fig:InAs_fc2v1_vs_k_selected_B}
\end{figure}

The firs type has significant width (even for very small values of the broadening parameter) and a behavior which is closely related to the miniband width and the density of states inside each miniband.
Namely, the density of states has local maxima at the miniband edges which is reflected in the corresponding absorption spectra.
The second type of the absorption spectrum has very small width for small $\eta$ and very sharp peak with a maximum much higher than one for the first type.
This type of the absorption spectrum corresponds to the magnetic field values at which the minibands collapse to a node of highly degenerated states.
The positions of absorption peaks move to higher photon energy as the magnetic field increases because of the increasing transition energies, while their heights and relative prominence vary with the field, reflecting changes in the oscillator strengths.
Increasing $\eta$ broadens each resonance: nearby features overlap, the spectrum becomes smoother, and the peak maxima decrease. At the largest width considered here, several field-dependent contributions merge into broad envelopes, obscuring fine miniband structure that is visible at small $\eta$.
Turning to Fig.~\ref{fig:magnetoabsorption_v1_c2} one can observe very small values for the absorption coefficient compared with $v1 \rightarrow c1$ transitions.
This is because in general the quantum states in the first miniband of the given band (valence or conduction) are similar with even parity states while the quantum states in the second miniband are similar with odd states.
These similarities are much significant for smaller values of magnetic field, when the shift of effective oscillator centers in the basis states has negligible effect.
This results in a very small values of the transition matrix element or the corresponding oscillator strength for a wide range of $k$-values in the FBZ which is visible in Fig.~\ref{fig:InAs_fc2v1_vs_k_selected_B}.
Here the distribution of the oscillator strength over the FBZ is plotted for the values of magnetic field induction which correspond to the oscillator strength minima in Fig.~\ref{fig:interband_transitions}.
We can see from the figure that with increasing $B$ the part of the FBZ contributing in the oscillator strength increases. Having this in mind, we can understand the totally different behavior of the absorption spectra in Fig.~\ref{fig:magnetoabsorption_v1_c2} from ones in Fig.~\ref{fig:magnetoabsorption_v1_c1}.
Namely, for $B=0$ only the near-edge regions of the FBZ contribute to the transitions leading to a very narrow and weak peak near the maximum of the transition energy.
For $B=4.2$T we have non-zero contribution from the whole FBZ leading to a wide absorption spectrum which reflects the distribution of the states in the minibands. Analogical explanations can be applied for the absorption spectra at other values of $B$ in Fig.~\ref{fig:magnetoabsorption_v1_c2}.
\section*{Summary}
We have investigated interband magnetoabsorption in a one-dimensional chain of planar InAs QRs under a perpendicular magnetic field. The electronic structure was calculated using a single-band effective-mass Hamiltonian for conduction electrons and a projected Luttinger Hamiltonian incorporating heavy-hole-light-hole coupling.
The magnetic field drives successive transformations of the conduction and valence minibands between dispersive and nearly dispersionless configurations. A particularly important situation occurs when the first conduction and valence minibands simultaneously approach their nodes at nearly the same magnetic field. In this regime, their energies become almost independent of the Bloch wave vector, resulting in a pronounced concentration of direct interband transition energies. This provides the physical origin of the narrow and intense absorption resonances observed in the \(v_1\rightarrow c_1\) channel.

The optical response is strongly influenced by the symmetry and spatial overlap of the electron and hole envelope functions. The \(v_1\rightarrow c_1\) transition retains substantial oscillator strength, whereas the \(v_1\rightarrow c_2\) transition is strongly suppressed by the approximate parity difference between the corresponding states. Magnetic-field-induced modifications of the wave functions progressively relax this suppression over parts of the FBZ at intermediate fields. In the high-field regime, the transition becomes increasingly weak as the states approach Landau-like configurations with opposite orbital parity.

The calculated absorption spectra demonstrate that the interplay between miniband dispersion and optical matrix elements determines both the spectral width and peak intensity. While miniband-node formation concentrates the transition energies, the oscillator strengths determine the amount of optical weight contributing to the resulting resonances. Finite spectral broadening further limits their resolution by merging nearby contributions and reducing the peak maxima.

Our results establish simultaneous conduction- and valence-miniband flattening as a mechanism for controlling interband magnetoabsorption in QR chains. The distinct responses of the two optical channels provide additional possibilities for magnetic-field control of infrared absorption and wavelength-selective photodetection.

\begin{acknowledgments}
This research was supported by the Higher Education and Science
Committee of RA under Grants No.~24LCG-1C004, 24AA-1C001 and 24WS-1C040.
The authors acknowledge the use of ChatGPT (OpenAI) for assistance with language editing and improving the clarity and presentation of the manuscript. All scientific content, analyses, and conclusions were developed and verified by the authors.
\end{acknowledgments}

\end{document}